\documentclass[letterpaper]{article} % DO NOT CHANGE THIS
\usepackage{aaai2027}  % DO NOT CHANGE THIS
\usepackage[hyphens]{url}  % DO NOT CHANGE THIS
\usepackage{graphicx} % DO NOT CHANGE THIS
\usepackage{natbib}  % DO NOT CHANGE THIS AND DO NOT ADD ANY OPTIONS TO IT
\usepackage{caption} % DO NOT CHANGE THIS AND DO NOT ADD ANY OPTIONS TO IT
\usepackage{amsmath,amssymb}
\usepackage{algorithm}
\usepackage{algorithmic}

\usepackage{booktabs}
\usepackage{multirow}

\title{Lorentz Prefix Entailment Cones for Hyperbolic Generative Product Retrieval}
\author{
    Gaoming Zhang\textsuperscript{\rm 1},
    Angqing Jiang\textsuperscript{\rm 1},
    Liyuan Kong\textsuperscript{\rm 2},
    Jianchun Song\textsuperscript{\rm 2},\\
    Yuan Zhan\textsuperscript{\rm 2},
    Wei Lin\textsuperscript{\rm 2},
    Defu Lian\textsuperscript{\rm 1}\corresponding
}
\affiliations{
    \textsuperscript{\rm 1}University of Science and Technology of China\\
    \textsuperscript{\rm 2}Meituan\\
    \{zzzgm, philipgaq\}@mail.ustc.edu.cn, liandefu@ustc.edu.cn\\
    \{kongliyuan, songjianchun, wangxiufei02, linwei31\}@meituan.com
}

\begin{document}

\maketitle
\begin{abstract}
Generative Retrieval (GR) has emerged as a promising paradigm for large-scale search, retrieving items through autoregressively generated Semantic Identifiers (SIDs). While hyperbolic space has shown great potential in dense retrieval for capturing taxonomical hierarchies and power-law distributions, its integration into GR remains largely unexplored. Existing methods typically construct SIDs via Euclidean quantization, reducing the induced prefix tree to a discrete constraint structure where parent-child relations lack geometric constraints. Consequently, standard Trie-based decoding cannot dynamically guide path expansion by hierarchical consistency. To address these, we propose \textbf{Lore}ntz Prefix Entailment Cones for Hyperbolic \textbf{G}enerative Product \textbf{R}etrieval (\textbf{LoreGR}). LoreGR first constructs SIDs using a Lorentz residual quantizer under hyperbolic distance. To preserve the tree taxonomy, we parameterize prefix nodes using depth-aware radial bands on the Lorentz manifold, modeling them as transitive hyperbolic entailment cones optimized via a pairwise structural loss. During inference, we align the final-layer decoder hidden states with geodesic prefix paths in the Lorentz tangent space to dynamically calibrate next-token logits before beam expansion. Extensive experiments on three public datasets and one proprietary industrial dataset demonstrate the effectiveness of our proposed framework.
\end{abstract}

\section{Introduction}

Product retrieval in modern e-commerce systems is both large-scale and structurally complex \cite{li2026kuaisearch,reddy2022shopping}. A query may refer to a broad category, a fine-grained product type, a brand-specific variant, or a long-tail item that appears rarely in interaction logs. The item space is therefore not merely a flat set of candidates. It often exhibits tree-like organization induced by categories, attributes, and semantic similarity, while the frequency distribution of products remains highly long-tailed \cite{park2008long}. These properties require that the retrieval model must represent coarse-to-fine product semantics, preserve capacity for long-tail items, and still support efficient search.

Generative Retrieval (GR) offers an attractive alternative to conventional dense retrieval. Instead of embedding a query and searching an external index, a sequence-to-sequence model directly generates a discrete Item IDentifier (ItemID) for the target \cite{tay2022transformer,bevilacqua2022autoregressive,wang2022neural}. Recent work in generative recommendation and retrieval further shows that Semantic Identifiers (SIDs) learned from item content can make generated codes more meaningful than arbitrary numeric identifiers \cite{rajput2023recommender}. A typical pipeline first trains a vector-quantized autoencoder to assign each item a sequence of semantic tokens, then trains a Transformer decoder \cite{vaswani2017attention,raffel2020exploring} to generate the target SID sequence.

Despite its promise, this paradigm still treats much of the hierarchy in SIDs as an implicit byproduct. First, SIDs are commonly obtained through Euclidean quantization \cite{rajput2023recommender}. Euclidean quantization assigns codes by local reconstruction or nearest-code distance, so sharing an early semantic token does not necessarily mean that two items share a coherent coarse-grained concept, nor does extending a prefix necessarily represent a refinement from a parent product group to a child subgroup. As a result, the SID prefix tree is only a discrete lookup structure whose parent-child relations are not geometrically constrained \cite{kuai2024breaking}. Second, vector-quantized codebooks are usually underutilized: if a small number of codes are selected too frequently, SID capacity is wasted and long-tail products become more likely to collide \cite{razavi2019generating}. Third, standard Trie-based decoding guarantees that generated token sequences correspond to existing SIDs, but it cannot dynamically guide path expansion by hierarchical consistency. Consequently, validity constraints alone do not provide a geometry-aware hierarchical signal during decoding \cite{nickel2017poincare,ganea2018hyperbolic}.

To address these limitations, we propose \textbf{Lore}ntz Prefix Entailment Cones for Hyperbolic \textbf{G}enerative Product \textbf{R}etrieval (\textbf{LoreGR}). LoreGR integrates hyperbolic geometry at both the SID construction and generative decoding levels. First, we replace Euclidean code assignment with a Lorentz residual quantizer under hyperbolic distance, yielding SIDs natively compatible with hyperbolic structures. To improve codebook utilization, we introduce a soft-assignment usage regularizer to encourage balanced code selection. Second, to preserve tree taxonomy, we parameterize prefix nodes using depth-aware radial bands on the Lorentz manifold, modeling them as transitive hyperbolic entailment cones optimized via a pairwise structural loss. Finally, during inference, we align the final-layer decoder hidden states with geodesic prefix paths in the Lorentz tangent space to dynamically calibrate next-token logits before beam expansion, seamlessly combining Trie hard constraints with geometric soft calibration. Our contributions are as follows:

\begin{itemize}
    \item We propose a hyperbolic SID method using a Lorentz residual quantizer under Lorentz distance with a smooth tangent projection to stabilize the exponential map and a usage regularizer to improve codebook utilization.
    \item We model the SID prefix tree using transitive hyperbolic prefix entailment cones. By parameterizing prefix nodes with depth-aware radial bands on the Lorentz manifold, we represent the hierarchical partial order of SIDs.
    \item We develop a dynamic, geometry-calibrated constrained decoding strategy. During inference, we align the final-layer decoder hidden states with geodesic prefix paths in the Lorentz tangent space to dynamically calibrate next-token logits before beam expansion.
    \item We conduct extensive experiments on three public datasets and one proprietary industrial dataset to demonstrate the effectiveness of our proposed framework.
\end{itemize}

\section{Related Work}

\paragraph{Generative Retrieval and Recommendation}
Generative retrieval (GR) maps queries directly to document or item identifiers via sequence-to-sequence models \cite{tay2022transformer, bevilacqua2022autoregressive, wang2022neural}. In recommendation, TIGER generates semantic identifiers (SIDs) produced by residual vector quantization \cite{rajput2023recommender}. Recent works have extended SID designs to large-scale industrial scenarios and joint scoring architectures \cite{fu2025forge,tikhonovich2026gryphon}. While replacing nearest-neighbor search with autoregressive generation is promising, existing SIDs remain discrete, lacking explicit geometric constraints to model prefix-level hierarchies in continuous space.

\paragraph{Semantic Identifiers and Vector Quantization}
SIDs are closely linked to discrete representation learning like VQ-VAE \cite{van2017neural} and residual vector quantization (RQ-VAE) \cite{lee2022autoregressive}. However, standard Euclidean RQ-VAE assumes a flat vector space and performs local residual subtraction ($\mathbf{r} - \hat{\mathbf{e}}$), which ignores the tree-like hierarchy of items and suffers from codebook underuse \cite{zhang2026preference}. Our work preserves the residual SID format but replaces flat Euclidean assignment with Lorentz-distance matching. We maintain residual tracking in the tangent space and apply a usage regularizer to improve codebook capacity \cite{wang2026face,liu2026rethinking}.

\paragraph{Hyperbolic Representation Learning}
Hyperbolic spaces, such as the Poincar\'{e} ball and Lorentz models, embed symbolic hierarchies with low distortion \cite{nickel2017poincare, nickel2018learning, ganea2018hyperbolic}. While popular for dense retrieval and graph networks, integrating hyperbolic geometry with generative retrieval remains largely unexplored. A core challenge is bridging the gap between continuous hyperbolic spaces and autoregressive decoding over discrete token SIDs. We bridge this gap by enforcing tree constraints over non-root prefix transitions.

\paragraph{Entailment Cones and Order Modeling}
Order embeddings and entailment cones model hierarchical partial orders and asymmetric relations \cite{vendrov2015order, ganea2018cones}. We adapt hyperbolic cones to SID prefix trees, representing each prefix node as a cone and observed parent-child transitions as containment edges. Unlike standard approaches, we leverage these cones during inference by projecting decoder hidden states onto the Lorentz tangent space to dynamically calibrate next-token logits. This ensures generated paths are both lexicographically valid and geometrically consistent.

\section{Method}

\begin{figure}[t]
    \centering
    \includegraphics[width=0.9\linewidth]{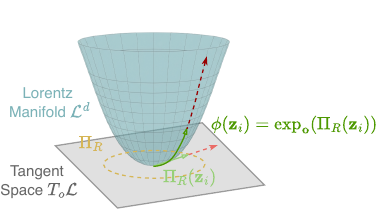}
    \caption{Smooth tangent projection followed by the Lorentz exponential map.}
    \label{fig:hyper_projection}
\end{figure}

\paragraph{Problem Formulation}
Let $\mathcal{I}$ denote an item catalog and let $q$ be a user query. In generative product retrieval (GR), each item $i \in \mathcal{I}$ is assigned a semantic identifier (SID) $s_i=(s_{i,1},\ldots,s_{i,M})$, where each $s_{i,m}$ is a discrete semantic token produced by the $m$-th quantizer. A sequence-to-sequence model is trained to generate $s_i$ autoregressively from $q$:
\begin{equation}
    p(s_i \mid q)=\prod_{m=1}^{M} p(s_{i,m} \mid q, s_{i,<m}).
\end{equation}
During inference, generated SIDs are mapped back to catalog items. Our method addresses two coupled questions: how to construct SIDs with geometry-aware residual quantization, and how to train and decode the generator so that legal SID continuations are consistent with the learned tree topology.

\begin{figure*}[t]
    \centering
    \includegraphics[width=\textwidth]{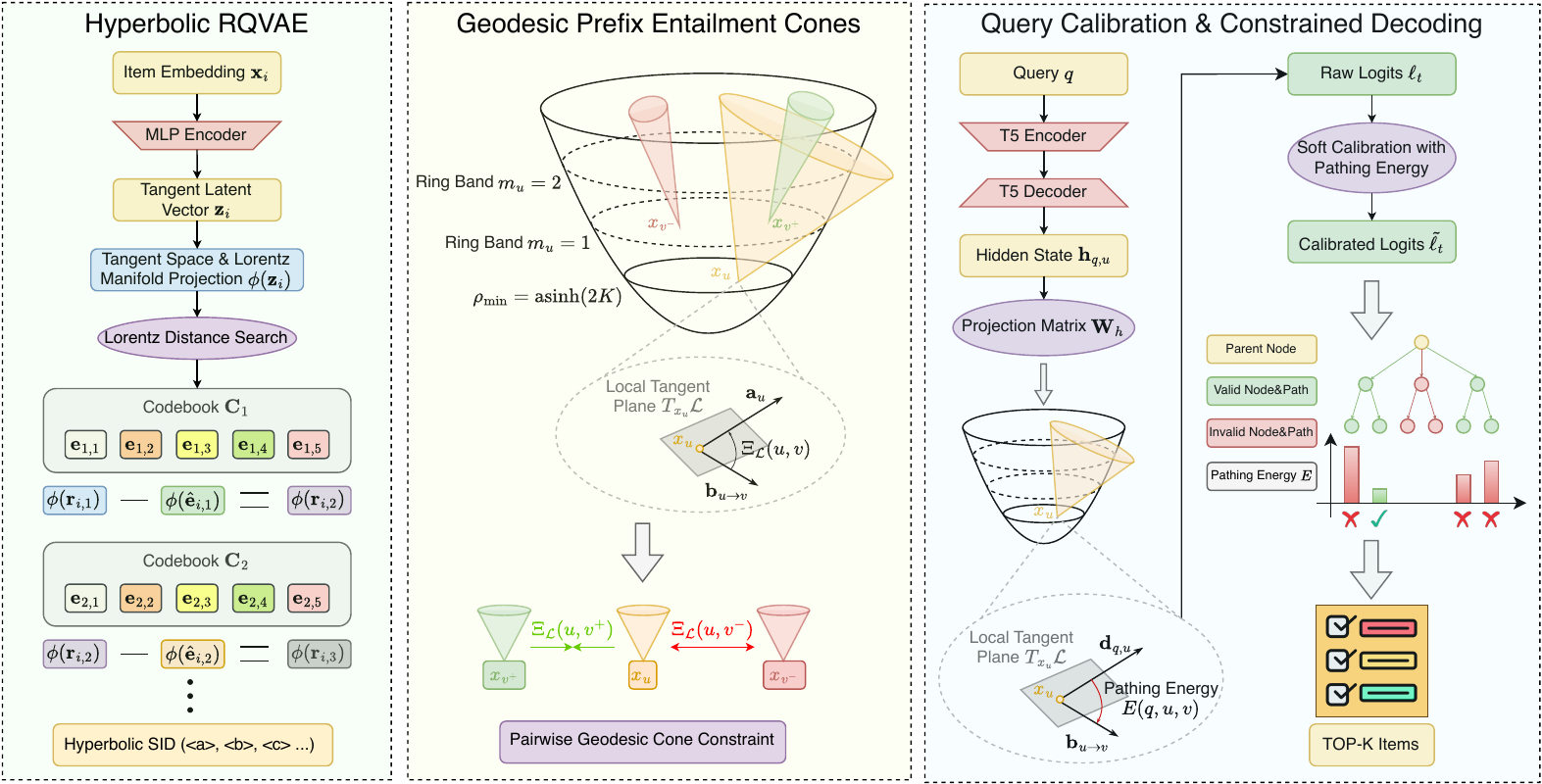}
    \caption{Overview of the proposed geometry-aware GR framework. }
    \label{fig:overall_method}
\end{figure*}

% The left stage constructs hyperbolic semantic identifiers with Lorentz-distance residual quantization. The middle stage models the induced SID prefix tree with learnable prefix entailment cones. The right stage trains a T5-style generator with prefix-cone supervision and performs Trie-constrained, cone-calibrated decoding.

\subsection{Hyperbolic Geometry Preliminaries}

We use the Lorentz model as the shared geometric interface for SID construction and prefix-cone modeling. Trainable vectors are stored in the tangent space at the origin. Before a tangent vector $\mathbf{v} \in \mathbb{R}^{d}$ is used in a hyperbolic computation, it is smoothly projected onto a bounded tangent ball:
\begin{equation}
    \Pi_R(\mathbf{v})=
    \frac{R\tanh(\|\mathbf{v}\|_2/R)}
    {\max(\|\mathbf{v}\|_2,\epsilon)}\mathbf{v},
\end{equation}
where $R$ is the maximum effective tangent radius and $\epsilon$ is a small constant for numerical stability. This projection leaves small vectors nearly unchanged and smoothly compresses large vectors, preventing the exponential map from producing unstable Lorentz points.

The projected vector is mapped to the Lorentz manifold $\mathcal{L}^d$ by the exponential map at the origin $\mathbf{o} = (1, \mathbf{0})$:
\begin{equation}
    \exp_{\mathbf{o}}(\mathbf{v})=
    \left[
    \cosh(\|\mathbf{v}\|_2),
    \frac{\sinh(\|\mathbf{v}\|_2)}{\max(\|\mathbf{v}\|_2,\epsilon)}\mathbf{v}
    \right].
\end{equation}
For two Lorentz points $\mathbf{x},\mathbf{y} \in \mathbb{R}^{d+1}$, the Lorentz inner product and distance are defined as
\begin{equation}
    \langle \mathbf{x},\mathbf{y}\rangle_{\mathcal{L}}
    = -\mathbf{x}_0\mathbf{y}_0+\sum_{j=1}^{d}\mathbf{x}_j\mathbf{y}_j,
\end{equation}
\begin{equation}
    d_{\mathcal{L}}(\mathbf{x},\mathbf{y})
    = \operatorname{arcosh}\left(-\langle \mathbf{x},\mathbf{y}\rangle_{\mathcal{L}}\right).
\end{equation}
For compactness, we write $\phi(\mathbf{v})=\exp_{\mathbf{o}}(\Pi_R(\mathbf{v}))$. The RQ-VAE encoder outputs and residual codebook parameters are maintained in tangent coordinates; the projection above is applied before the corresponding Lorentz-distance or cone-violation computation.

\subsection{Hyperbolic RQVAE}

Given an item embedding $\mathbf{x}_i \in \mathbb{R}^D$ in the Euclidean space, an MLP encoder produces a tangent latent vector
\begin{equation}
    \mathbf{z}_i=f_{\operatorname{enc}}(\mathbf{x}_i).
\end{equation}
We then apply $M$ residual quantizers. Let $\mathbf{r}_{i,1}=\mathbf{z}_i$ be the initial residual, let $C_m$ be the codebook size of quantizer $m$, and let $\mathbf{e}_{m,k}$ denote the tangent parameter of code $k$ in that quantizer. At layer $m$, assignment is performed by nearest-neighbor search under Lorentz distance:
\begin{equation}
    k_{i,m}^{*}=
    \arg\min_k
    d_{\mathcal{L}}
    \left(
    \phi(\mathbf{r}_{i,m}),
    \phi(\mathbf{e}_{m,k})
    \right).
\end{equation}
The selected tangent code is
$\hat{\mathbf{e}}_{i,m}=\mathbf{e}_{m,k_{i,m}^{*}}$; its Lorentz image is used only in geometric computations. The residual and quantized representation are updated as
\begin{equation}
    \mathbf{r}_{i,m+1}=\mathbf{r}_{i,m}-\hat{\mathbf{e}}_{i,m},
    \quad
    \mathbf{z}_i^{q}=\sum_{m=1}^{M}\hat{\mathbf{e}}_{i,m}.
\end{equation}
The quantized latent is passed to the decoder to obtain the reconstructed embedding: $\hat{\mathbf{x}}_i=f_{\operatorname{dec}}(\mathbf{z}_i^{q})$. Gradients are propagated through the discrete assignment using the straight-through estimator. The selected indices across quantizers form the discrete SID:
\begin{equation}
    s_i=\langle {\tt <a\_}k_{i,1}^{*}{\tt >},
    {\tt <b\_}k_{i,2}^{*}{\tt >},\ldots,
    {\tt <d\_}k_{i,M}^{*}{\tt >}\rangle .
\end{equation}

\paragraph{RQ-VAE Training Objective}
The RQ-VAE is trained with a reconstruction and a residual quantization term. Hyperbolic geometry is used for residual code assignment and codebook learning, whereas reconstruction remains Euclidean because the target item features are Euclidean text embeddings:
\begin{equation}
    \mathcal{L}_{\mathrm{rec}}
    =
    \|\hat{\mathbf{x}}_i-\mathbf{x}_i\|_2^2.
\end{equation}
For each quantizer, the codebook and commitment losses are computed with Lorentz distance:
\begin{equation}
    \mathcal{L}_{\mathrm{cb}}^{m}
    =
    d_{\mathcal{L}}
    \left(
    \phi(\operatorname{sg}(\mathbf{r}_{i,m})),
    \phi(\hat{\mathbf{e}}_{i,m})
    \right),
\end{equation}
\begin{equation}
    \mathcal{L}_{\mathrm{com}}^{m}
    =
    \beta
    d_{\mathcal{L}}
    \left(
    \phi(\mathbf{r}_{i,m}),
    \phi(\operatorname{sg}(\hat{\mathbf{e}}_{i,m}))
    \right),
\end{equation}
where $\operatorname{sg}(\cdot)$ denotes the stop-gradient operator, and $\beta$ is a hyperparameter controlling the commitment strength. 

To reduce codebook underuse, we add a soft-assignment usage regularizer. Let $D_{i,k}^{(m)} = d_{\mathcal{L}}(\phi(\mathbf{r}_{i,m}), \phi(\mathbf{e}_{m,k}))$ be the Lorentz distance between the projected residual and the codebook point on the manifold. The probability is defined as:
\begin{equation}
    p_{i,k}^{(m)}=
    \frac{\exp(-D_{i,k}^{(m)}/\tau)}
    {\sum_{j=1}^{C_m}\exp(-D_{i,j}^{(m)}/\tau)},
\end{equation}
where $\tau$ is a temperature hyperparameter. Let $\bar{p}_{k}^{(m)}$ denote the empirical average of $p_{i,k}^{(m)}$ over training examples. The usage loss encourages the average soft assignment to approach the uniform distribution:
\begin{equation}
    \mathcal{L}_{\mathrm{use}}^{m}
    =
    C_m\sum_{k=1}^{C_m}
    \left(\bar{p}_{k}^{(m)}-\frac{1}{C_m}\right)^2.
\end{equation}
The differentiable loss for quantizer $m$ is therefore
\begin{equation}
    \mathcal{L}_{\mathrm{vq}}^{m}
    =
    \mathcal{L}_{\mathrm{cb}}^{m}
    +\mathcal{L}_{\mathrm{com}}^{m}
    +\lambda_u\mathcal{L}_{\mathrm{use}}^{m},
\end{equation}
where $\lambda_u$ weights the usage regularizer. The overall RQ-VAE training objective is
\begin{equation}
    \mathcal{L}_{\mathrm{RQVAE}}
    =
    \mathcal{L}_{\mathrm{rec}}
    +
    \sum_{m=1}^{M}\mathcal{L}_{\mathrm{vq}}^{m}.
\end{equation}

\subsection{Geodesic Prefix Entailment Cones}

After SIDs are constructed, they induce a prefix tree. To model the full taxonomic chain, we define prefix entailment cones across all generation steps. Let $\mathcal{E}^+$ denote the set of transitions from a parent prefix $u=s_{i,<m}$ to a child prefix $v=s_{i,\le m}$ for all steps $m \in \{2, \ldots, M\}$. The empty SID prefix is represented by the Lorentz origin $\mathbf{o}$,
which serves only as the reference for cone axes; no aperture or cone loss is defined at $\mathbf{o}$ because of the origin singularity.

For every non-root prefix node $u$ of depth $m_u$, we maintain a unit tangent direction $\boldsymbol{\omega}_u\in\mathbb{S}^{d-1}$ and a scalar radial parameter $\zeta_u$. We parameterize its Lorentz radius by a depth-aware radial band. Let
\begin{equation}
    K=\frac{\sinh(R)}{2}\sigma(k_{\mathrm{raw}}),
    \qquad
    \rho_{\min}=\operatorname{asinh}(2K),
\end{equation}
where $k_{\mathrm{raw}}$ is a learned scalar. Since $K<\sinh(R)/2$, we have $\rho_{\min}<R$. We then set
\begin{equation}
    \begin{aligned}
    \rho_u={}&\rho_{\min}+(R-\rho_{\min})
    \frac{m_u-1+\sigma(\zeta_u)}{M}, \\
    \mathbf{x}_u={}&\exp_{\mathbf{o}}(\rho_u\boldsymbol{\omega}_u).
    \end{aligned}
\end{equation}
Thus, every non-root prefix lies in the valid radial domain $\rho_u>\rho_{\min}$ of the transitive entailment cone family~\cite{ganea2018cones}. Moreover, the non-overlapping radial bands ensure $\rho_v>\rho_u$ for every parent-child edge $(u,v)$, so the same safe Lorentz point $\mathbf{x}_u$ is used whenever prefix $u$ occurs as a parent, child, negative, or decoding candidate.

For numerical stability, let $\alpha(\mathbf{x},\mathbf{y})=\max\{-\langle \mathbf{x},\mathbf{y}\rangle_{\mathcal{L}},1\}$ and define the logarithmic map by its continuous extension:
\begin{equation}
    \operatorname{Log}_{\mathbf{x}}(\mathbf{y})=\lambda(\mathbf{x},\mathbf{y})
    \left(\mathbf{y}-\alpha(\mathbf{x},\mathbf{y})\mathbf{x}\right),
\end{equation}
where
\begin{equation}
    \lambda(\mathbf{x},\mathbf{y})=
    \begin{cases}
    \dfrac{\operatorname{arcosh}(\alpha(\mathbf{x},\mathbf{y}))}
    {\sqrt{\alpha(\mathbf{x},\mathbf{y})^2-1}}, & \alpha(\mathbf{x},\mathbf{y})>1+\epsilon,\\
    1, & \alpha(\mathbf{x},\mathbf{y})\leq1+\epsilon.
    \end{cases}
\end{equation}
This convention yields $\operatorname{Log}_{\mathbf{x}}(\mathbf{x})=\mathbf{0}$ without a $0/0$ evaluation. The outward hierarchy cone axis $\mathbf{a}_u\in T_{\mathbf{x}_u}\mathcal{L}$ and parent-to-child direction $\mathbf{b}_{u\rightarrow v}\in T_{\mathbf{x}_u}\mathcal{L}$ are
\begin{equation}
    \mathbf{a}_u=-\operatorname{Log}_{\mathbf{x}_u}(\mathbf{o}),
    \qquad
    \mathbf{b}_{u\rightarrow v}=\operatorname{Log}_{\mathbf{x}_u}(\mathbf{x}_v).
\end{equation}
Let $A_u=\langle \mathbf{a}_u,\mathbf{a}_u\rangle_{\mathcal{L}}$, $B_{uv}=\langle \mathbf{b}_{u\rightarrow v},\mathbf{b}_{u\rightarrow v}\rangle_{\mathcal{L}}$, and $C_{uv}=\langle \mathbf{a}_u,\mathbf{b}_{u\rightarrow v}\rangle_{\mathcal{L}}$. We compute the geodesic hyperbolic angle using the numerically stable equivalent of $\arccos$:
\begin{equation}
    \Xi_{\mathcal{L}}(u,v)=
    \operatorname{atan2}
    \left(\sqrt{\left[A_uB_{uv}-C_{uv}^{2}\right]_+},C_{uv}\right).
\end{equation}
The nonzero radial separation above guarantees $A_u,B_{uv}>0$ for each modeled edge. The transitive aperture is formulated directly in the Lorentz model as
\begin{equation}
    \psi(\mathbf{x}_u)=
    \arcsin\left(\frac{2K}{\sqrt{\mathbf{x}_{u,0}^{2}-1}}\right).
\end{equation}
Under this construction, the zeroth coordinate is $\mathbf{x}_{u,0}=\cosh(\rho_u)$, which implies that the spatial norm is $\sqrt{\mathbf{x}_{u,0}^2-1} = \sinh(\rho_u)$. Since $\rho_u > \rho_{\min} = \operatorname{asinh}(2K)$, we have $\sinh(\rho_u) > 2K$, mathematically ensuring that the argument to the arcsin remains strictly bounded below $1$ and avoiding numerical instability.

The geodesic cone membership violation is defined as $\mathcal{E}_{\mathrm{cone}}(u,v)=\left[\Xi_{\mathcal{L}}(u,v)-\psi(\mathbf{x}_u)\right]_+$. For compactness, let $\mathcal{E}_{uv}=\mathcal{E}_{\mathrm{cone}}(u,v)$. We optimize the prefix structure using a pairwise contrastive loss. Within a minibatch $\mathcal{B}$, we retain each positive edge once, sample a same-depth negative prefix outside its subtree, and denote the resulting triplets by $\mathcal{T}_{\mathcal{B}}$:
\begin{equation}
    \mathcal{L}_{\mathrm{cone}}=
    \frac{1}{|\mathcal{T}_{\mathcal{B}}|}
    \sum_{(u,v^+,v^-)\in\mathcal{T}_{\mathcal{B}}}
    \left(\mathcal{E}_{uv^+}+
    \left[\gamma-\mathcal{E}_{uv^-}\right]_+\right),
\end{equation}
where $v^-$ is the corresponding negative prefix sampled at the same depth level but outside the subtree of $u$, and $\gamma$ is a margin parameter. This pairwise constraint forces descendants to lie inside the cone while pushing non-descendants outward, preventing radial collapse while maintaining strict transitivity.
Gradients from $\mathcal{L}_{\mathrm{cone}}$ propagate through $\psi(\mathbf{x}_u)$ to optimize $k_{\mathrm{raw}}$ and $\zeta_u$, while updating $\boldsymbol{\omega}_u$ through $\Xi_{\mathcal{L}}$; thus, apertures and cone directions are learned jointly to admit descendants and reject non-descendants.

\subsection{Query-Contextualized Calibration and Constrained Decoding}

To align the generative language model with the geometric space, we establish a dynamic, query-conditioned pathing mechanism during both training and inference. Specifically, during training, the prefix-conditioned decoder hidden state $\mathbf{h}_{q,u}$ (denoted as $\mathbf{h}_{i,m}$ for step $m \geq 2$) is the final-layer decoder state at the position predicting $s_{i,m}$, which is conditioned on the query $q_i$ and the shifted target prefix $s_{i,<m}$. During beam search, the final decoder state of each active hypothesis is extracted at each step to compute the query-conditioned calibration before beam expansion, while the decoder KV caches and prefix states are reindexed together with surviving beams.

For generation steps $m \geq 2$, we project $\mathbf{h}_{q,u}$ to $\mathbb{R}^{d+1}$ using a learnable projection matrix $\mathbf{W}_h$ and project it orthogonally onto the parent node's tangent space $T_{\mathbf{x}_u}\mathcal{L}$:
\begin{equation}
    \mathbf{d}'_{q,u} = \mathbf{W}_h \mathbf{h}_{q,u} + \langle \mathbf{x}_u, \mathbf{W}_h \mathbf{h}_{q,u} \rangle_{\mathcal{L}} \mathbf{x}_u.
\end{equation}
The query-guided direction vector $\mathbf{d}_{q,u}$ is normalized as:
\begin{equation}
    \mathbf{d}_{q,u} = \frac{\mathbf{d}'_{q,u}}{\sqrt{\langle \mathbf{d}'_{q,u}, \mathbf{d}'_{q,u}\rangle_{\mathcal{L}} + \epsilon}}.
\end{equation}
For a legal candidate transition $v$, we define the query-conditioned pathing energy $E(q,u,v)$ in $T_{\mathbf{x}_u}\mathcal{L}$ as:
\begin{equation}
    E(q,u,v)
    =
    1 -
    \frac{\langle \mathbf{d}_{q,u}, \mathbf{b}_{u\rightarrow v}\rangle_{\mathcal{L}}}
    {\sqrt{\langle \mathbf{b}_{u\rightarrow v},\mathbf{b}_{u\rightarrow v}\rangle_{\mathcal{L}} + \epsilon}}.
\end{equation}
Let $\ell_t$ be the raw language model logit for candidate token $t$. During decoding, we restrict candidate selection to the Trie-legal set $\mathcal{A}(u)$ and apply a soft calibration with the query-conditioned pathing energy:
\begin{equation}
    \tilde{\ell}_t = 
    \begin{cases}
        \ell_t, & \text{if } m = 1, \\
        \ell_t-\eta E(q,u,v_t), & \text{if } m \geq 2,
    \end{cases}
    \quad t\in\mathcal{A}(u),
\end{equation}
where $\eta$ controls the strength of the geometric calibration, and $v_t$ is the prefix node reached by appending token $t$ to $u$.

\paragraph{Generator Training Objective}
To ensure the generative model is fully aware of the geometric layout, we train the generator with the calibrated logits. The cross-entropy loss at step $m$ is restricted to Trie-legal candidates:
\begin{equation}
    \mathcal{L}_{i,m}^{\mathrm{CE}}
    =
    -\log
    \frac{\exp(\tilde{\ell}_{s_{i,m}})}
    {\sum_{t\in\mathcal{A}(s_{i,<m})}\exp(\tilde{\ell}_t)}.
\end{equation}
The minibatch sequence loss is the position-weighted mean of these calibrated cross-entropy terms:
\begin{equation}
    \mathcal{L}_{\mathrm{seq}}
    =
    \frac{1}{|\mathcal{B}|}
    \sum_{(q_i,s_i)\in\mathcal{B}}
    \sum_{m=1}^{M}
    \frac{1}{\sqrt{m}}
    \mathcal{L}_{i,m}^{\mathrm{CE}}.
\end{equation}
The final objective function for joint optimization of the retriever parameters and the geometric embeddings is:
\begin{equation}
    \mathcal{L}_{\mathrm{GR}}
    =
    \mathcal{L}_{\mathrm{seq}}
    +
    \lambda_{\mathrm{cone}}\mathcal{L}_{\mathrm{cone}},
\end{equation}
where $\lambda_{\mathrm{cone}}$ controls the regularization strength of the partial order. Because the calibrated CE loss is used in both training and inference, the language model and the prefix cones co-evolve, providing a geometry-calibrated generation pathway.

\section{Experiments}

\subsection{Experimental Settings}

\subsubsection{Datasets}
We evaluate on four large-scale real-world product retrieval datasets. \textbf{ESCI-us}~\cite{reddy2022shopping} is the English subset of the Amazon Shopping Queries dataset, where real product search queries are annotated with graded relevance labels. \textbf{KuaiSearch}~\cite{li2026kuaisearch} is a large-scale e-commerce search corpus from KuaiShou platform with real search queries, product texts, interaction signals, and long-tail product distributions. \textbf{Amazon}~\cite{cai2025large} contains product search instructions and item targets from a real-world Amazon shopping environment. \textbf{Local-Life} is an industrial dataset collected from search logs on a large local-life service platform, containing natural-language queries and heterogeneous item texts. Tab.~\ref{tab:dataset_stat} summarizes the dataset statistics.

\begin{table}[t]
    \centering
    \small % 满足 AAAI 规定的 9pt-10pt 标准学术字体大小
    \setlength{\tabcolsep}{3mm} % 通过微调列距，控制表格整体宽度并完美居中
    \begin{tabular}{lrrr}
        \toprule
        \textbf{Dataset} & \textbf{\#Items} & \textbf{\#Queries} & \textbf{\#Q-I Pairs} \\
        \midrule
        ESCI-us & 1,215,854 & 97,346 & 1,818,825 \\
        KuaiSearch & 6,634,118 & 295,561 & 682,228 \\
        Amazon & 35,772 & 9,070 & 9,070 \\
        Local-Life & 10,145,542 & 3,089,026 & 3,089,026 \\
        \bottomrule
    \end{tabular}
    \caption{Statistics of the datasets used in our experiments.}
    \label{tab:dataset_stat}
\end{table}

\subsubsection{Baselines}
We compare with representative baselines from four categories: sparse retrieval methods, including \textbf{BM25}~\cite{robertson2009probabilistic}, \textbf{Doc2Query}~\cite{nogueira2019document}, and \textbf{DeepCT}~\cite{dai2019context}; dense retrieval methods, including \textbf{DPR}~\cite{karpukhin2020dense}, \textbf{Sen-T5}~\cite{ni2021sentence}, and \textbf{MPNet}~\cite{song2020mpnet}; hyperbolic retrieval methods, including \textbf{Poincar{\'e}}~\cite{nickel2017poincare}, \textbf{HyperML}~\cite{vinh2020hyperml}, and \textbf{HyperRAG}~\cite{cao2025hyperbolicrag}; and generative retrieval methods, including \textbf{DSI}~\cite{tay2022transformer}, \textbf{NCI}~\cite{wang2022neural}, \textbf{TIGER}~\cite{rajput2023recommender}, \textbf{LTRGR}~\cite{li2023learning}, \textbf{MERGE}~\cite{zhang2025multi}, and \textbf{COBRA}~\cite{yang2026sparse}.

\begin{table*}[t]
    \centering
    \small % 保持官方建议的 9pt 尺寸，确保在 pdf 中渲染为标准尺寸
    \setlength{\tabcolsep}{1.15mm} % 极度压缩列间距以取代 resizebox，防止双栏大表向右溢出边界
    \begin{tabular}{c|c|ccc|ccc|ccc|ccc}
    \toprule
    \multirow{2}{*}{\textbf{Type}} & \multicolumn{1}{c|}{\multirow{2}{*}{\textbf{Model}}} & \multicolumn{3}{c|}{\textbf{ESCI-us}} & \multicolumn{3}{c|}{\textbf{KuaiSearch}} & \multicolumn{3}{c|}{\textbf{Amazon}} & \multicolumn{3}{c}{\textbf{Local-Life}} \\ \cmidrule(lr){3-5} \cmidrule(lr){6-8} \cmidrule(lr){9-11} \cmidrule(lr){12-14}
        & \multicolumn{1}{c|}{} & R@10 & R@50 & NDCG@50 & R@10 & R@50 & HR@50 & R@10 & R@50 & NDCG@50 & R@10 & R@50 & MRR@10 \\ \midrule
    \multirow{3}{*}{Spa.} & BM25 & 0.0480 & 0.0932 & 0.0811 & 0.0706 & 0.1564 & 0.2088 & 0.4807 & 0.6780 & 0.3887 & 0.2531 & 0.3415 & 0.0997 \\
        & Doc2Query & 0.0551 & 0.1410 & 0.1015 & 0.0784 & 0.1772 & 0.2382 & 0.5064 & 0.6904 & 0.4039 & 0.2971 & 0.3959 & 0.1374 \\
        & DeepCT & \underline{0.0626} & 0.1486 & 0.0997 & 0.0760 & 0.1898 & 0.2531 & 0.5869 & 0.7622 & 0.4708 & 0.3718 & 0.4387 & 0.1913 \\ \midrule
    \multirow{3}{*}{Den.} & DPR & 0.0552 & 0.1765 & 0.1104 & 0.0826 & \underline{0.2079} & 0.2769 & 0.2010 & 0.3413 & 0.1666 & 0.3153 & 0.4820 & 0.1582 \\
        & Sen-T5 & 0.0458 & 0.1363 & 0.0845 & 0.0673 & 0.1622 & 0.2227 & 0.5690 & 0.7967 & 0.4376 & 0.2360 & 0.3802 & 0.0956 \\
        & MPNet & 0.0294 & 0.0879 & 0.0531 & 0.0619 & 0.1279 & 0.1970 & 0.5961 & 0.7755 & 0.4719 & 0.1820 & 0.3210 & 0.0815 \\ \midrule
    \multirow{3}{*}{Hyp.} & Poincar{\'e} &0.0591 & 0.1728 & 0.1032 & 0.0792 & 0.1863 & 0.2520 & 0.5319 & 0.7533 & 0.4064 & 0.2794 & 0.4331 & 0.1249 \\
        & HyperML & 0.0621 & 0.1884 & 0.1080
        & 0.0824 & 0.1928 & 0.2583
        & 0.5851 & 0.7718 & 0.4547
        & 0.3422 & 0.5458 & 0.1702 \\
        & HyperRAG & 0.0449 & 0.1435 & 0.0918
        & 0.0743 & 0.1727 & 0.2211
        & 0.4528 & 0.6356 & 0.3594
        & 0.2631 & 0.3824 & 0.1061 \\ \midrule
    \multirow{7}{*}{GR} & DSI & 0.0217 & 0.0552 & 0.0433 & 0.0623 & 0.1369 & 0.2018 & 0.4181 & 0.6202 & 0.3414 & 0.1868 & 0.3056 & 0.0836 \\
        & NCI & 0.0432 & 0.1006 & 0.0803 & 0.0591 & 0.1270 & 0.1781 & 0.3765 & 0.5836 & 0.3139 & 0.2540 & 0.3951 & 0.1014 \\
        & LTRGR & 0.0316 & 0.0944 & 0.0629 & 0.0688 & 0.1501 & 0.2184 & 0.5143 & 0.7025 & 0.4062 & 0.2608 & 0.4644 & 0.1120 \\
        & TIGER & 0.0487 & 0.1335 & 0.0814 & 0.0731 & 0.1796 & 0.2427 & 0.5387 & 0.7292 & 0.4237 & 0.2659 & 0.4068 & 0.1073 \\
        & MERGE & 0.0612 & 0.1903 & 0.1070 & 0.0858 & 0.2033 & 0.2625 & 0.5697 & 0.7819 & 0.4523 & 0.3850 & 0.5828 & 0.2389 \\
        & COBRA & 0.0585 & \underline{0.1950} & \underline{0.1126} & \underline{0.0890} & 0.2074 & \underline{0.2803} & \underline{0.6205} & \underline{0.8474} & \underline{0.4906} & \underline{0.5020} & \underline{0.6057} & \underline{0.2810} \\ \cmidrule(l){2-14}
        & \textbf{Ours} & \textbf{0.0907} & \textbf{0.2180} & \textbf{0.2031} & \textbf{0.0972} & \textbf{0.2135} & \textbf{0.2918} & \textbf{0.6979} & \textbf{0.8930} & \textbf{0.5064} & \textbf{0.5523} & \textbf{0.7462} & \textbf{0.3248} \\ \bottomrule
    \end{tabular}
    \caption{Performance comparison on four datasets. Boldface indicates results that significantly outperform all baselines according to paired $t$-tests at the $p < 0.05$ level, and underlining denotes the second-best results.}
    \label{tab:main_results}
    \end{table*}

\subsubsection{Implementation Details}
We utilize BERT-base~\cite{devlin2019bert} for raw text representation and T5-base~\cite{raffel2020exploring} for the GR backbone (Chinese-BERT-base and mT5-base for Chinese datasets). In the SID construction stage, the Hyperbolic SID-RQVAE uses 3 layers of residual quantizers with the codebook size of $512$ for each quantizer and the maximum tangent radius of $3$. We use the AdamW optimizer and train the autoencoder for 500 epochs with the commitment loss weight $\beta=0.5$ and the usage loss weight $\lambda_u=0.1$.
For downstream GR training, we initialize the generator from T5-base and train for $50$ epochs with the prefix-cone loss weight $\lambda_{\rm cone}=0.5$. During inference, we use beam search with candidate size $50$ and cone calibration with the weight $\eta=0.2$. Following the collision-expansion protocol of TIGER and MERGE~\cite{rajput2023recommender,zhang2025multi}, a generated SID shared by multiple items is expanded to all associated catalog items, with duplicates removed in beam order before item-level evaluation.

\subsection{Overall Results}
Reported in Tab.~\ref{tab:main_results}, LoreGR consistently achieves the best scores across all datasets, with improvements over baselines being statistically significant, demonstrating its robustness across varying scales, domains, and languages.

The comparison among GR baselines shows that standard semantic identifiers do not fully address hierarchical structures. LoreGR outperforms TIGER and MERGE, which use Euclidean residual quantization, as well as LTRGR and COBRA, which omit joint prefix geometry. These results support assigning codes via Lorentz distance and structuring the prefix tree with depth-aware radial bands and geodesic entailment cones. Consistent improvements on both recall and ranking metrics indicate that the learned structure assists in both item recovery and precise ranking.

LoreGR also outperforms hyperbolic baselines such as Poincar{\'e}, HyperML, and HyperRAG. While these baselines embed queries and items in hyperbolic spaces, they do not model a discrete SID tree or utilize prefix-level constraints during inference. Conversely, LoreGR integrates hyperbolic SID construction, transitive prefix cones, and query-contextualized calibration over Trie-legal paths. This validates the design of our unified framework, whose individual components are examined in the following ablation study.

\subsection{Ablation Study}
We conduct ablations on ESCI-us and Local-Life to isolate the contribution of each component. Tab.~\ref{tab:ablation} summarizes the controlled variants. For \textit{SID construction}, \textbf{Euclidean SID} replaces Lorentz-distance residual assignment with its Euclidean counterpart while keeping the same RQ-VAE architecture, and \textbf{w/o Usage Regularizer} removes $\mathcal{L}_{\rm use}$ from the RQ-VAE objective. For \textit{cone geometry}, \textbf{Tangent-space Cone} replaces the proposed geodesic Lorentz cone with a tangent-space angular approximation; \textbf{w/o Negative Edges} removes non-descendant negatives from $\mathcal{L}_{\rm cone}$; and \textbf{w/o Structural Cone Loss} omits $\mathcal{L}_{\rm cone}$ entirely. For \textit{decoding and calibration}, \textbf{Static Cone Calibration} replaces the query-conditioned pathing energy with a query-independent cone violation, \textbf{Trie-only} retains only hard Trie masking with raw language-model logits, and its nested \textbf{No Constraint} variant additionally removes the Trie and decodes over the unrestricted vocabulary.

\begin{table}[t]
    \centering
    \small % 调整为合规的最小表格字号 (9pt)，替换了绝对禁用的 \scriptsize
    \setlength{\tabcolsep}{1.2mm} % 通过适当压缩列距，保证 5 列数据能够在单栏空间内完美自适应对齐
    \begin{tabular}{l|cc|cc}
        \toprule
        \textbf{Variant} & \multicolumn{2}{c|}{\textbf{ESCI-us}} & \multicolumn{2}{c}{\textbf{Local-Life}} \\
        \cmidrule(lr){2-3} \cmidrule(lr){4-5}
        & R@10 & N@50 & R@10 & M@10 \\
        \midrule
        \textbf{Full LoreGR} & \textbf{0.0907} & \textbf{0.2031} & \textbf{0.5523} & \textbf{0.3248} \\
        \midrule
        \multicolumn{5}{l}{\textit{SID Construction}} \\
        \hspace{0.8em}Euclidean SID & 0.0791 & 0.1768 & 0.4994 & 0.2900 \\
        \hspace{0.8em}w/o Usage Regularizer & 0.0852 & 0.1915 & 0.5369 & 0.3132 \\
        \midrule
        \multicolumn{5}{l}{\textit{Cone Geometry}} \\
        \hspace{0.8em}Tangent-space Cone & 0.0828 & 0.1863 & 0.5210 & 0.3026 \\
        \hspace{0.8em}w/o Negative Edges & 0.0844 & 0.1907 & 0.5316 & 0.3095 \\
        \hspace{0.8em}w/o Structural Cone Loss & 0.0785 & 0.1724 & 0.4938 & 0.2821 \\
        \midrule
        \multicolumn{5}{l}{\textit{Decoding and Calibration}} \\
        \hspace{0.8em}Static Cone Calibration & 0.0837 & 0.1851 & 0.5179 & 0.2983 \\
        \hspace{0.8em}Trie-only & 0.0804 & 0.1779 & 0.5037 & 0.2868 \\
        \hspace{1.6em}No Constraint & 0.0742 & 0.1606 & 0.4761 & 0.2674 \\
        \bottomrule
    \end{tabular}
    \caption{Ablation results on ESCI-us and Local-Life.}
    \label{tab:ablation}
\end{table}

The results demonstrate that each component contributes to overall performance. Replacing hyperbolic SID construction with Euclidean residual quantization degrades all retrieval metrics. Omitting the usage regularizer also reduces performance, though to a lesser extent, confirming that balanced code utilization enhances SID quality beyond geometric alignment.

The cone ablations highlight the importance of modeling prefix containment with geodesic Lorentz geometry. The tangent-space approximation underperforms our geodesic formulation, suggesting that the geodesic formulation is more effective for modeling the induced SID hierarchy. Removing negative edges yields a small drop, while omitting the structural cone loss causes the largest decline, suggesting that non-descendant repulsion helps avoid degenerate cone configurations.

Finally, both query-conditioned calibration and hard constraints contribute substantially to performance. Static calibration underperforms the query-conditioned mechanism, showing that a query-independent prior cannot resolve query-specific branching. Trie-only decoding further lowers performance, while unrestricted decoding yields the lowest scores. This confirms that the Trie ensures path validity while query-conditioned calibration effectively ranks candidates.

\subsection{Hyperparameter Analysis}
\begin{figure}[t]
    \centering
    \includegraphics[width=\linewidth]{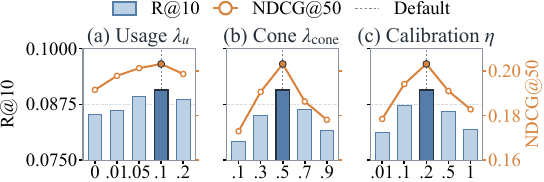}
    \caption{Hyperparameter analysis on ESCI-us.}
    \label{fig:hyperparameter_analysis}
\end{figure}

We evaluate the sensitivity of three hyperparameters on ESCI-us: usage regularization weight $\lambda_u$, cone loss weight $\lambda_{\mathrm{cone}}$, and calibration weight $\eta$, as shown in Fig.~\ref{fig:hyperparameter_analysis}. Both metrics peak near the default settings. Low $\lambda_u$ leaves the codebook underutilized, while excessive regularization hurts reconstruction. The cone loss performs best at an intermediate weight that maintains prefix order without overriding token supervision. Finally, weak calibration offers limited guidance, while overly strong calibration suppresses language model probabilities. The stable trends indicate that LoreGR is robust to moderate hyperparameter variations.

\subsection{Hyperbolic SID Quality Analysis}
We assess whether the learned SIDs possess the expected hierarchical and capacity properties. We compare Euclidean RQ-VAE SIDs from TIGER~\cite{rajput2023recommender}, the query-aligned SIDs of MERGE~\cite{zhang2025multi}, and LoreGR under a capacity of three quantizers with $512$ codes each. Evaluated slices of ESCI-us include: \textit{Overall} (complete test set), \textit{Long-tail} (targets in the bottom $10\%$ of training frequencies), \textit{Cold-start} (items with no training interaction), and \textit{Complex Query} (queries in the top decile of tokenized length containing negation, numerical-unit, or comparison).

For query $q$ with target SID $s_q^*$, let $\operatorname{Top10}(q)$ represent the top-10 retrieved SIDs. The Prefix Hit Rate at depth $m$ is:
\begin{equation}
    \operatorname{PHR@10}(m)
    =\frac{1}{|\mathcal{Q}|}
    \sum_{q\in\mathcal{Q}}
    \mathbb{I}\!\left[
    \max_{\hat{s}\in\operatorname{Top10}(q)}
    \operatorname{LCP}(\hat{s},s_q^*)\geq m
    \right],
\end{equation}
where $\operatorname{LCP}$ is the common-prefix length, differentiating coarse alignment from exact matches. To measure identifier capacity over target subset $\mathcal{I}_{\mathcal{S}}$, we compute the Independent Code Rate (ICR):
\begin{equation}
    \operatorname{ICR}(\mathcal{S})
    =
    \frac{\left|\left\{s_i : i\in\mathcal{I}_{\mathcal{S}}\right\}\right|}
    {|\mathcal{I}_{\mathcal{S}}|},
\end{equation}
where higher ICR denotes fewer SID collisions. We also compare the retrieval metrics of these SID methods across the slices.

\begin{figure}[t]
    \centering
    \includegraphics[width=\linewidth]{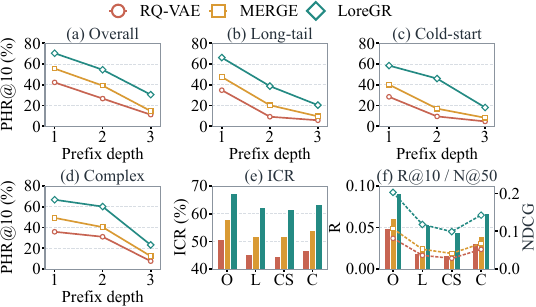}
    \caption{SID quality on ESCI-us.}
    \label{fig:sid_quality_analysis}
\end{figure}

Fig.~\ref{fig:sid_quality_analysis} shows three key trends. First, although PHR@10 naturally decreases from coarse to fine depths, LoreGR maintains higher prefix agreement at every step. On long-tail targets, agreement drops sharply after the first prefix. For cold-start items, Euclidean SIDs decay early, whereas LoreGR preserves better agreement through the second prefix. For complex queries, all methods retain coarse matches but decline at the final token, highlighting compositional reasoning as a bottleneck. Second, LoreGR's improvements are most notable on these challenging slices where flat Euclidean identifiers are less effective. Third, LoreGR achieves the highest ICR and strongest overall metrics on all slices. These diagnostics are consistent with improved SID distinctiveness and prefix-level retrieval behavior under LoreGR.

\section{Conclusion}

In this paper, we introduced \textbf{LoreGR}, a geometry-aware GR framework designed to bridge the gap between continuous taxonomic hierarchies and discrete SIDs. LoreGR addresses the limitations of standard flat Euclidean quantization and rigid Trie-only decoding by using Lorentz geometry for SID assignment and prefix-structure modeling. Extensive experiments on three public benchmarks and one proprietary industrial dataset demonstrate that LoreGR yields statistically significant improvements over competitive sparse, dense, and generative retrieval baselines. The diagnostic analyses further validate that incorporating Lorentz geometry enhances both SID distinctiveness and prefix-level retrieval behavior.

\section*{Acknowledgments}
The work was supported by grants from the National Natural Science Foundation of China (No. 92367110), and the Meituan Research Fund.

\bibliography{aaai2027}

\end{document}